# Topological Symmetry-Broken Abrupt $\phi$-Bridge Ordered by the Golden Ratio in Classical and Quantum Phase Transitions of $^4He$

Rho Shin Myong[1,*]

[1]School of Aerospace Engineering, Gyeongsang National University, Jinju, Gyeongnam 52828, Republic of Korea

**ABSTRACT**. A topological theory of the emergence of five distinct regimes, one bridge, and two transitions in $^4He$ is developed from a functional of seven order parameters. Under the singular-partitioning pressure order, the golden ratio ($\phi$) is identified as the umbilic that orders the $\phi$-bridge and initiates topological bifurcations. The theory unifies the classical and quantum critical phenomena within a single $\phi$-tri-junction formalism. The abrupt $\phi$-bridge, defined by a topological cusp, shows a second-order algebraic singularity in the fluctuation space, whereas lock-in/lock-out transitions exhibit a logarithmic singularity that turns into a stronger power-law divergence in the specific heat.

As one of the lightest elements, $^4He$ serves as a textbook example of macroscopic quantum coherence in strongly interacting many-body systems [1,2]. Under varying temperature and pressure conditions, it exhibits a rich variety of classical and quantum phase transitions, down to absolute zero temperature [3].

Over the past century, a series of pioneering contributions has significantly advanced our understanding of phase transitions and superfluid dynamics in $^4He$. These include London’s [4] connection of the $\lambda$-transition to Bose-Einstein condensation, Landau’s [5–7] macroscopic two-fluid hydrodynamics, Ginzburg-Landau’s [8] field-theoretic order parameter, Feynman’s [9–10] path-integral microscopic formulation, and Gross-Pitaevskii’s [11–12] ground-state dynamics. Concurrently, the foundational concepts of universality and scaling were established through Onsager’s exact lattice solutions [13] and Wilson’s renormalization group theory [14]. These formalisms were further extended by Kosterlitz-Thouless’s [15] topological phase transitions, Hohenberg-Halperin’s [16] dynamic critical scaling, and Sachdev’s [17] quantum criticality paradigm.

However, because these classic theoretical studies were tailored to specific temperature regimes or approximation limits, certain open questions remain. First, mapping the phase diagram across an extensive pressure range with an exact theoretical description of the emergence of various phases and transitions has proven challenging because of $^4He$’s highly correlated nature. Second, capturing both the classical thermodynamics of normal fluids and the subtleties of quantum fluids within a unified predictive formalism has faced inherent theoretical difficulties. Third, many of these approaches are constrained by lattice approximations and reduced dimensionality, rather than resolving a genuine three-dimensional (3D) continuum.

To address these unexplored domains, based on several foundational principles, this study introduces a phase-space topological formulation: first, it fully maps the phase diagram and elucidates the causal mechanisms underlying the emergence of five topologically distinct regimes by capturing spatio-temporal strong interactions in a 3D continuum; second, it establishes a single tri-junction theory that seamlessly links classical and quantum phenomena by anchoring the thermal critical point, $\lambda$-transition, and the quantum phase transition at absolute zero temperature; and finally, it theoretically reveals the nature of both the classical and quantum phase transitions, including the $\lambda$-transition (designated here as the $\phi$-bridge, reflecting its topological and equilibrium nature.)

Starting from the concept of Boltzmann’s gain ($[\quad]^*$; post or inverse) and loss ($[\quad]$; pre or forward) [18–21], a kinetic equation of the fluctuation $f(\boldsymbol{r}, \boldsymbol{v}, t)$ is derived as a functional of the *two intermediate sets* $\widehat{\mathcal{F}}, \widehat{\mathcal{F}}^*$, where $\widehat{\mathcal{F}}$ comprises the fluctuation, enhancement-exclusion, and pressure dependence,

$$\frac{\partial \hat{f}}{\partial \hat{t}} = C\left[n, \widehat{\mathcal{F}}, \widehat{\mathcal{F}}^*\right] \text{ where } \widehat{\mathcal{F}} \equiv \left\{\hat{f}, \epsilon(\alpha), \Phi(\alpha)\right\}. \quad (1)$$

Here we use the term ‘fluctuation’ specifically for the deviation of the kinetic distribution from its calortropic thermodynamic branch [22]. Additionally, $\hat{f} = f/f_{ref}$, $\hat{t} = t/\tau_{ref}$, where $f_{ref}$, $\tau_{ref}$ are taken as $Gm^3/(2\pi\hbar)^3$, $\hbar/k_BT$ (statistical weight $G$, the reference mass $m$, the Planck constant $\hbar$, the Boltzmann constant $k_B$), respectively. $n$ is a number (2 for duality, $1 \leq n < 2$ for non-duality), $\epsilon(\alpha)$ is $\pm 1$, depending on Bose-like enhancement ($+1$) [23,24] or Pauli-like exclusion ($-1$) [25–27], and $\Phi(\alpha)$ represents the pressure ($\alpha$) dependence. The $C$ term is expressed as a functional of seven order parameters.

Through the enhancement-exclusion mechanism, the right-side term, $C\left[n, \widehat{\mathcal{F}}, \widehat{\mathcal{F}}^*\right]$, becomes

$$\hat{f}^{*^n}\left[1 + \epsilon\Phi(\alpha)\hat{f}\right]^n - \hat{f}^n\left[1 + \epsilon^*\Phi^*(\alpha)\hat{f}^*\right]^n. \quad (2)$$

*Contact author: myong@gnu.ac.kr

Other descriptions of the physical reasoning behind (2) are given in the paper on a non-ergodic *H*-bridge (analogous to the present $\phi$-bridge) and transitions in configuration space of nonvolatile glass [28].

After dropping the hat symbol, this *duality*-based (and *non-duality*-based) kinetic master equation (DKME), transformed from the Boltzmann-Nordholm-Uehling-Uhlenbeck [18,20,29,30] equation at a fundamental level (from a binary collisional dilute gas to a strongly interacting many-body system), becomes

$$
\begin{aligned}
\frac{\partial f}{\partial t} &= C[n, \mathcal{F}, \mathcal{F}^*] \\
&= C^*_{gain}[n, \mathcal{F}, \mathcal{F}^*] - C_{loss}[n, \mathcal{F}, \mathcal{F}^*] \\
&= {f^*}^n[1 + \epsilon\Phi(\alpha)f]^n - f^n[1 + \epsilon^*\Phi^*(\alpha)f^*]^n.
\end{aligned} \tag{3}
$$

The gain–loss form for duality ($n = 2$), $C[2, \mathcal{F}, \mathcal{F}^*]$, is *decomposed* into the time-asymmetric collisional and time-symmetric constrained forms,

$$
\begin{aligned}
&C^*_{gain}[2, \mathcal{F}, \mathcal{F}^*] - C_{loss}[2, \mathcal{F}, \mathcal{F}^*] \\
&= C_{coll}[2, \mathcal{F}, \mathcal{F}^*] \cdot C_{cons}[2, \mathcal{F}, \mathcal{F}^*] \\
&= \{f^* - f + [\epsilon\Phi]^{(-)}ff^*\} \cdot \{f^* + f + [\epsilon\Phi]^{(+)}ff^*\},
\end{aligned} \tag{4}
$$

where $[\epsilon\Phi]^{(-)} \equiv \epsilon\Phi(\alpha) - \epsilon^*\Phi^*(\alpha)$, $[\epsilon\Phi]^{(+)} \equiv \epsilon\Phi(\alpha) + \epsilon^*\Phi^*(\alpha)$. Neglecting the fluctuation-coupling term $[\epsilon\Phi]^{(\pm)}ff^*$ leads to $(f^* - f) \cdot (f^* + f) = {f^*}^2 - f^2$, that is, $(f^* - f)$ related to the ergodic Maxwell-Boltzmann distribution function, together with a non-negative term $(f^* + f)$, which becomes zero only when $f, f^* \to 0$. Note that the $n = 1$ case is a fundamental sub-regime with the time-asymmetric collisional backbone $C_{coll}[2, \mathcal{F}, \mathcal{F}^*]$ only, while the $1 < n < 2$ case is a sub-regime that is defined as a fraction with an odd numerator and denominator.

The theory is built upon three pillars: first, two fluctuations based on Boltzmann’s gain–loss and nonequilibrium entropy production (NEP); second, Bose-Einstein’s enhancement and Fermi-Dirac’s exclusion; and finally, the form $C[n, \mathcal{F}, \mathcal{F}^*]$ in the fluctuation space and the intermediate sets $\mathcal{F}, \mathcal{F}^*$.

The duality ($n = 2$), the most critical concept in the theory, originates from its twofold role in phase space: a primary collisional-thermal order and a *hidden, geometrically constrained* order. Starting from uniform ergodic states at high temperatures, the theory establishes a continuous transition upon cooling from the collision-dominated regime (like a dilute gas) to the constraint-governed regime (like a strongly interacting many-body system [31]). This naturally yields a global topological picture of evolution with one equilibrium bridge and two nonequilibrium transitions in general—behavior closely echoed in nonvolatile glasses in the configuration space [28].

In the case of a quantum material, $^4He$, for $\alpha = (p - p_\lambda)/(p_{CP} - p_\lambda)$, we have a singular-partitioning type pressure dependency: $\Phi(\alpha) = \alpha, \Phi^*(\alpha) = (\alpha - 1)^{-1}$. By imposing a progressive transition from enhancement-dominated ($\epsilon, \epsilon^* = 1$) to exclusion-incorporated ($\epsilon = -1, \epsilon^* = 1$) regimes, an order set, $\{n, \epsilon, \epsilon^*\}$, defines the five *topologically* distinct regimes: the sub-atmospheric, the near-atmospheric, the supercritical, the high-pressure, and the very-high-pressure regimes in order of increasing pressure,

$$
\begin{gathered}
\Omega_1: \{2,1,1\},\ \ \Omega_2: \{2,1,1\}, \\
\Omega_3: \{2,1,1\},\ \ \Omega_4: \{2,-1,1\}, \Omega_5: \{1,-1,1\}.
\end{gathered} \tag{5}
$$

The Boltzmann-type nonequilibrium entropy density $S(\boldsymbol{r}, t)$ is defined by ($\langle\ \ \rangle$ representing the integral in velocity space)

$$
\begin{gathered}
-\rho k_B^{-1}S(\boldsymbol{r}, t) = \left\langle\left| f\ln f^n - \left[\left(\epsilon\Phi(\alpha)\right)^{-1} + f\right] \cdot \ln[1 + \epsilon\Phi(\alpha)f]^n \right|\right\rangle, \\
-\rho k_B^{-1}S^*(\boldsymbol{r}, t) = \left\langle\left| f^*\ln {f^*}^n - \left[\left(\epsilon^*\Phi^*(\alpha)\right)^{-1} + f^*\right] \cdot \ln[1 + \epsilon^*\Phi^*(\alpha)f^*]^n \right|\right\rangle.
\end{gathered} \tag{6}
$$

This form is necessary for proving the *H* theorem and is suggested by the gain–loss term, $C[n, \mathcal{F}, \mathcal{F}^*]$. By using the broken time-reversal symmetry, $C[n, \mathcal{F}, \mathcal{F}^*] = -C[n, \mathcal{F}^*, \mathcal{F}]$, we find the Boltzmann-type NEP $\sigma$ in the non-negative form ($\sigma$ being non-dimensionalized by $k_B/2$),

$$
\sigma = \left\langle\left| \ln(C^*_{gain}/C_{loss})(C^*_{gain} - C_{loss}) \right|\right\rangle \geq 0. \tag{7}
$$

The evaluation of the NEP via the modulus $|\ \ |$ is necessary by the topological fluctuation theorem [32,33]. It becomes a two-dimensional (2D) function of $(f, f^*)$,

$$
\begin{gathered}
\sigma = \left\langle\left| \left\{ \ln\left(\frac{{f^*}^n}{[1+\epsilon^*\Phi^*(\alpha)f^*]^n}\right) - \ln\left(\frac{f^n}{[1+\epsilon\Phi(\alpha)f]^n}\right) \right\} \cdot \right.\right. \\
\left.\left. \{{f^*}^n[1 + \epsilon\Phi(\alpha)f]^n - f^n[1 + \epsilon^*\Phi^*(\alpha)f^*]^n\} \right|\right\rangle.
\end{gathered} \tag{8}
$$

By means of the *H* theorem, we obtain the equilibrium distribution functions,

$$
\begin{gathered}
f_e = \frac{1}{f_{MB}^{-1} - \epsilon\Phi(\alpha)}, f_e^* = \frac{1}{f_{MB}^{*-1} - \epsilon^*\Phi^*(\alpha)}, \\
f_{MB} = e^{-[\beta(H-\mu_e)/n]} = e^{-\beta H/n} \cdot \frac{n_f}{f_{ref}}\left(\frac{m_f\beta/n}{2\pi}\right)^{3/2},
\end{gathered} \tag{9}
$$

*Contact author: myong@gnu.ac.kr

where $\beta = 1/k_B T$, the kinetic fluctuation Hamiltonian $H = m_f v_f^2/2$, $\mu_e$ is the normalization factor (or the chemical potential), and $n_f$ is the fluctuation number density. When the third equation is solved for the temperature $\beta$ (or $T$), it becomes an exponential-algebraic transcendental equation that yields an exact closed-form solution via the Lambert $W$ function, as detailed in [28].

There exist two topological lock-in and lock-out (equivalently, nonequilibrium first-order transitions in the temperature-specific heat domain), away from the ergodic Maxwell-Boltzmann limit ($f, f^* \to 0$), in (8) of $\sigma(f, f^*)$, defined by two logarithmic singularities,

$$
\begin{aligned}
& f \to \alpha^{-1} \text{ from } 1 + \epsilon\Phi(\alpha) f \to 0 \text{ when } \begin{cases} \epsilon = -1, \\ \alpha > \alpha_{QPT}, \end{cases} \\
& f^* \to 1 - \alpha \text{ from } 1 + \epsilon^*\Phi^*(\alpha) f^* \to 0 \text{ when } \begin{cases} \epsilon^* = 1, \\ \alpha < 1. \end{cases}
\end{aligned} \tag{10}
$$

Topology is a mathematical concept concerned with properties that remain invariant under continuous transformations, and it appears in various disciplines including magnetohydrodynamics (MHD) [34–36], dilute gases [37,38], and quantum phases of matter [39]. From (4) and (8), when $\alpha$ in the supercritical regime $\Omega_3$ ($\epsilon, \epsilon^* = 1$) is equal to the *golden ratio* $\phi$, the most irrational number,

$$
\Phi(\alpha) = \Phi^*(\alpha) \Rightarrow \alpha^2 - \alpha - 1 = 0 \Rightarrow \phi = \frac{1+\sqrt{5}}{2}, \tag{11}
$$

the term $[\epsilon\Phi]^{(-)}$ vanishes, the time-asymmetric term $C_{coll}[\mathcal{F}, \mathcal{F}^*]$ reduces to $(f^* - f)$, and $C[2, \mathcal{F}, \mathcal{F}^*]$ and $\sigma(f, f^*)$ become zero with *large* values of $f, f^*$.

The golden ratio $\phi \cong 1.618$ has long been recognized as a universal constant underlying a diverse spectrum of nonlinear and critical phenomena in nature [40], as manifested in the spatial symmetry of quasi-crystals [41], the conformal critical point of the Ising model [42,43], and the critical point where the Maxwell and Langmuir slip models converge in rotating Couette flows [44]. The presence of $\phi$ in the $\phi$-bridge in $^4He$ provides definitive evidence of a shared critical mechanism operating across distinct physical problems.

Figure 1 shows the phase diagram in $(T, P)$ space and trajectories in the fluctuation space. Given the 2D constraints and non-negative NEP, the present topological structure exhibits strictly non-intersecting contours and structural stability [34,45]. Consequently, the evolutionary trajectories closely follow these non-overlapping iso-dissipative $\sigma$ contours, directly governing the overall topology of a Hamiltonian-like 2D field [28, Eqn. (15)]. Five $C[n, \mathcal{F}^*, \mathcal{F}]$-ordered topologically distinct regimes are defined by two intermediate points, the $\phi$-bifurcation point ($\phi$-BP) and $\phi$-termination point ($\phi$-TP), and two end points, the critical point (CP) and the quantum phase transition (QPT) point.

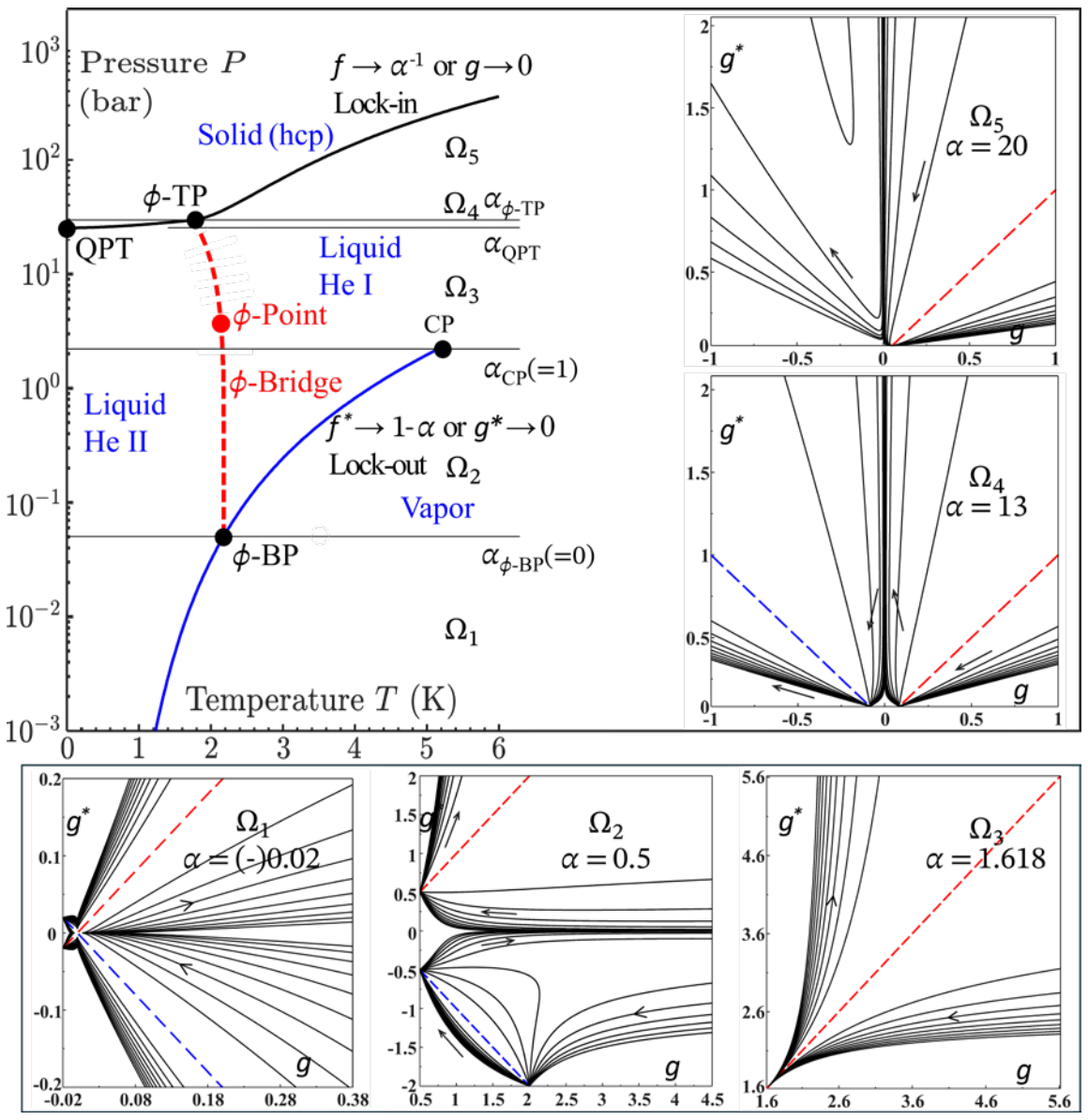

FIG 1. The global phase diagram of $^4He$. Five distinct regimes in $(T, P)$ space and corresponding topological trajectories in $(g, g^*)$ space: $\Omega_1$ ($\alpha = -0.02$), $\Omega_2$ ($\alpha = 0.5$), $\Omega_3$ ($\alpha = \phi$), $\Omega_4$ ($\alpha = 13$), $\Omega_5$ ($\alpha = 20$). The red dotted line represents a $\phi$-bridge connecting the $\phi$-bifurcation point ($\phi$-BP) (or $\lambda$-point), the $\phi$-point, and the $\phi$-termination point ($\phi$-TP) (or triple point). The black solid line represents the transition, $f \to \alpha^{-1}$, connecting QPT, $\phi$-TP, and the high-pressure limit, while the blue solid line represents the transition, $f^* \to 1 - \alpha$, connecting CP, $\phi$-BP, and the low-pressure limit.

A so-called *blow-up* process is suitable for elucidating the complex topology of $^4He$ with large fluctuations $f, f^*$. We introduce a Poincaré-type algebraic transformation,

$$
\begin{aligned}
& g = \epsilon\Phi(\alpha) + f^{-1} \left(g \geq \epsilon\Phi(\alpha)\right), \\
& g^* = \epsilon^*\Phi^*(\alpha) + f^{*-1} \left(g^* \geq \epsilon^*\Phi^*(\alpha)\right), \\
& g - g^* = [\epsilon\Phi]^{(-)} \text{ (when } f, f^* \to \infty\text{)}.
\end{aligned} \tag{12}
$$

Based on the geometric principles of Poincaré compactification [34,46], this transformation maps the unbounded domain onto a well-defined, compact boundary given by the line $g - g^* = [\epsilon\Phi]^{(-)}$ in the $(g, g^*)$ space. While standard Poincaré methods typically project infinity onto the coordinate origin, our approach essentially blows up the singular point at infinity into a line, resolving directional ambiguities

*Contact author: myong@gnu.ac.kr

and enabling a precise, localized investigation of the underlying physical mechanisms.

The NEP $\sigma$ in (8) then becomes ($n = 2$)

$$\sigma(g, g^*) = \left\langle \left| \frac{\{\ln g^{*2} - \ln g^2\} \cdot (g^* - g) \cdot (g^* + g)}{[g - \epsilon \varPhi(\alpha)]^2 [g^* - \epsilon^* \varPhi^*(\alpha)]^2} \right| \right\rangle. \quad (13)$$

Thus, the $\phi$-bridge in $\varOmega_2 \sim \varOmega_4$ has an algebraic singularity of order 2 at blow-up fluctuations, $g = \varPhi(\alpha), g^* = \varPhi^*(\alpha)$, whereas the lock-in and lock-out transitions (10) exhibit a logarithmic singularity. The five regimes consist of four duality-governed $\varOmega_1 \sim \varOmega_4$ and one non-duality-governed $\varOmega_5$. Upon cooling, the vapor state in the region with $g > g^*$ moves left, turns right, and then undergoes five combinations of phase transitions and abrupt bridges: in order of increasing pressure, $g^* \to 0$, $g^* \to 0$ & $g = g^*$, $g = g^*$, $g = g^*$ & $g \to 0$, $g \to 0$. In $\varOmega_5$ ($n = 1$), $\sigma$ becomes $\left\langle \left| \frac{\{\ln g^* - \ln g\} \cdot (g^* - g)}{[g + \varPhi(\alpha)][g^* - \varPhi^*(\alpha)]} \right| \right\rangle$ with no constraint sub-term $(g^* + g)$. The logarithmic term now has an imaginary part across the singularity $g \to 0$ (or $f \to \alpha^{-1}$), experiencing a *topological phase shift* ($\pm i\pi$) [32,33], analogous to the 180° magnetic field flip-over across the MHD intermediate shock singularity [34–36].

Notably, via the *umbilic* [34–36], $\phi$, and integer quantization, our $\phi$-tri-junction theory (expressed by the following two equations) unifies the CP (classical thermodynamics), $\phi$-bridge (macroscopic quantum coherence), and QPT (microscopic quantum phase transition dominated by quantum zero-point fluctuation) spread over $\varOmega_1 \sim \varOmega_4$ regimes,

$$\begin{gathered} \phi[U(1) \cdot Z_2 \cdot C_3 + I_{gr}](p_{CP} - p_{\phi-BP}) + p_{\phi-BP} \\ = p_{QPT}, \\ (\phi + Z_2)[U(1) \cdot Z_2 \cdot C_3 + I_{gr}]p_0 = p_{QPT}, \end{gathered} \quad (14)$$

where $p_0(= \hbar^2/mr_0^5)$ is the pressure scale at 0 K, $r_0$ is the effective blocking radius, $U(1)(= 1)$ denotes the global gauge symmetry, $Z_2(= 2)$ denotes the 2-fold symmetry, $C_3(= 3)$ denotes the 3-fold symmetry, and $I_{gr}(= 1)$ denotes the ground state. The causal chain that links two fluctuations, symmetry breaking, a superfluid with 6-fold correlation ($C_6$), and a periodic, double-layered (ABAB⋯) hexagonal close-packed (hcp) crystal structure operates through a sequential mechanism embedded in (1), (8) or (13), (11), (14): $[2, \mathcal{F}, \mathcal{F}^*] \Rightarrow \phi \Rightarrow U(1) \cdot Z_2 \Rightarrow C_3 \Rightarrow Z_2 \cdot C_3 \Rightarrow p_0, C_6(\mathrm{hcp}) \Rightarrow p_{CP} - p_{\phi-BP} - p_{QPT}$.

This 6-fold correlated superfluid state evolves into a macroscopic hexagonal vortex lattice under external rotation [47–51]. As the system cools from the classical critical point, fluctuations are hierarchically channeled toward the 0 K quantum phase transition, revealing that the ground-state 6-fold correlation and hcp quantum-solid topology are a geometric destiny pre-encoded in high-temperature correlations. When transitioning from a superfluid to a quantum solid, however, the system fails to maintain the quantum phase-locking of its atoms, as the intense localization of atoms within the hcp crystal lattice destroys long-range phase coherence, precluding the emergence of supersolidity [52,53] in $^4$He.

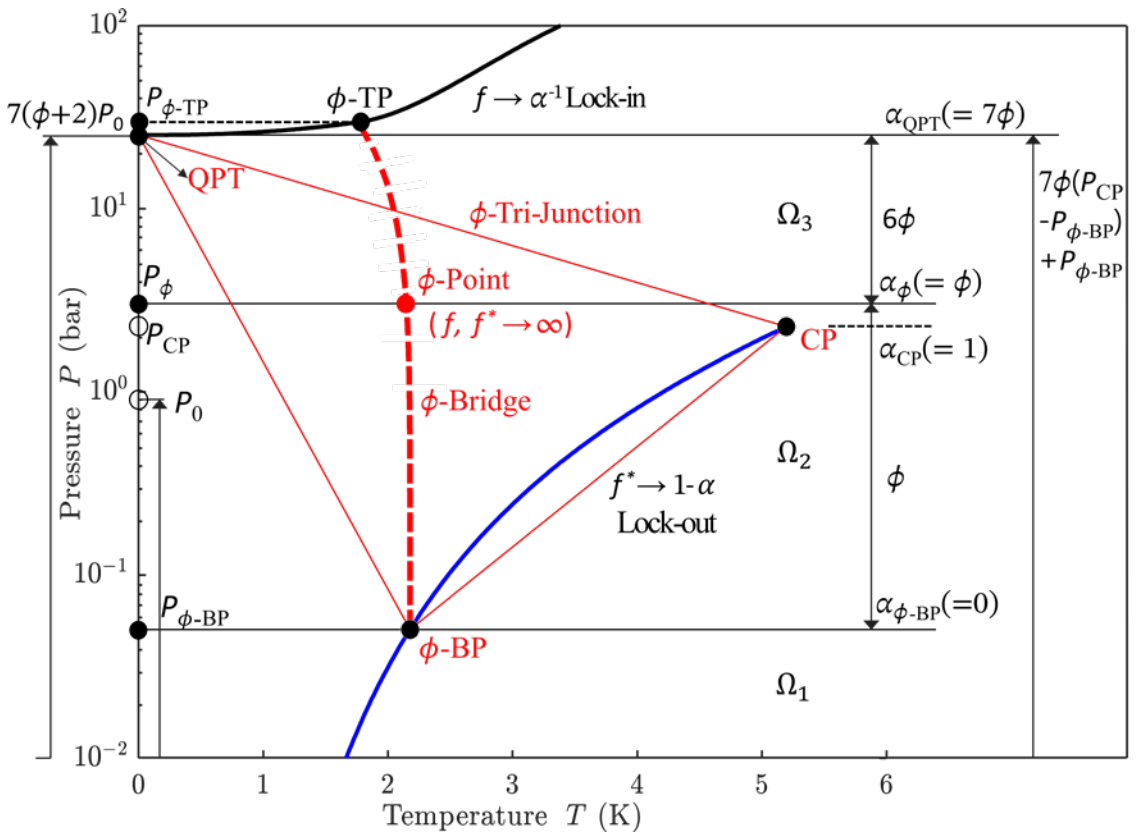

FIG 2. The $\phi$-tri-junction (a triangle connecting $\phi$-BP, CP, and QPT) and a graphical representation of integer quantization and $\phi$-ordered classical-quantum integrated equations. For given accurately measurable data $p_{QPT}$ (25.316 bar), $p_{\phi-BP}$ (0.050418 bar), our theory predicts $p_{CP}$ (2.2811 bar), $p_\phi$ (3.6597 bar), $p_0$ (0.99960 bar), and $r_0$ ($4.4131 \cdot 10^{-10}\ m$).

Figure 2 provides a graphical representation of integer quantization and the two $\phi$-ordered classical-quantum integrated equations given in (14), using an enlarged $\phi$-tri-junction domain consisting of the umbilic $\phi$-point, $\phi$-BP, CP, and QPT. The central $\phi$-point plays a pivotal dual role in the $(T, P)$ space: one, as the apex of symmetry breaking, where fluctuations peak with decreasing temperature; and another, as the topological umbilic [34–36], where high- and low-pressure (upper $\varOmega_3 - \varOmega_4 - \varOmega_5$ and lower $\varOmega_3 - \varOmega_2 - \varOmega_1$) mirror-symmetric regimes converge while fully preserving their topological invariants—thereby representing the ultimate manifestation of unbroken geometric symmetry. This mirror symmetry via $\phi$-bridge is echoed in the *H*-bridge of nonvolatile glass [28, Fig. 2]. This is topologically possible due to the blow-up process, by detaching the lock-in ($f \to \alpha^{-1}$) transition line from the *H*-bifurcation point (*H*-BP) in the phase diagram of glass and morphing it into the QPT point in the phase diagram of $^4$He.

Within this holistic viewpoint, the elusive body-centered cubic (bcc) crystal phase near the $\phi$-TP, with highly localized, non-universal bounds like the 25.5–26.3 bar and 1.44–1.78 K limits, caused by the emergence of $n = 1$ *non-duality* order, lacks the topological leverage to perturb the cooling topology and thus does not represent a primary structural regime. Instead, the π-phase inversion of the complex order parameter [54–56] coupled with a first-order entropy jump acts as a coexistence buffer zone analogous to $H_2O$'s high-pressure polymorphic enclave. This points to a topological unification of phase transitions: classical Landau symmetry breaking represents a topological screening regime (via $n = 2$ duality), whereas dimensional or thermodynamic constraints—as in the 2D system [15] or the $^4He$'s bcc domain—force an exposure regime where complex-plane topology manifests explicitly.

*Contact author: myong@gnu.ac.kr

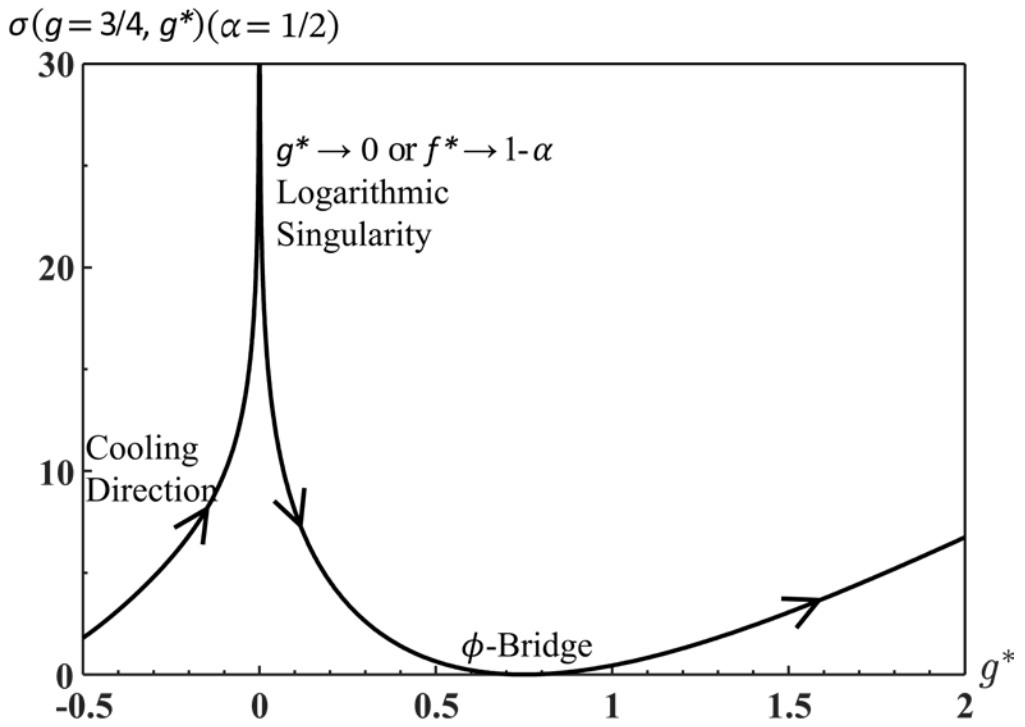

FIG 3. NEP variations near the lock-out transition and $\phi$-bridge for a fixed value of $g = 0.75$ in regime $\Omega_2$ $(\alpha = 0.5)$.

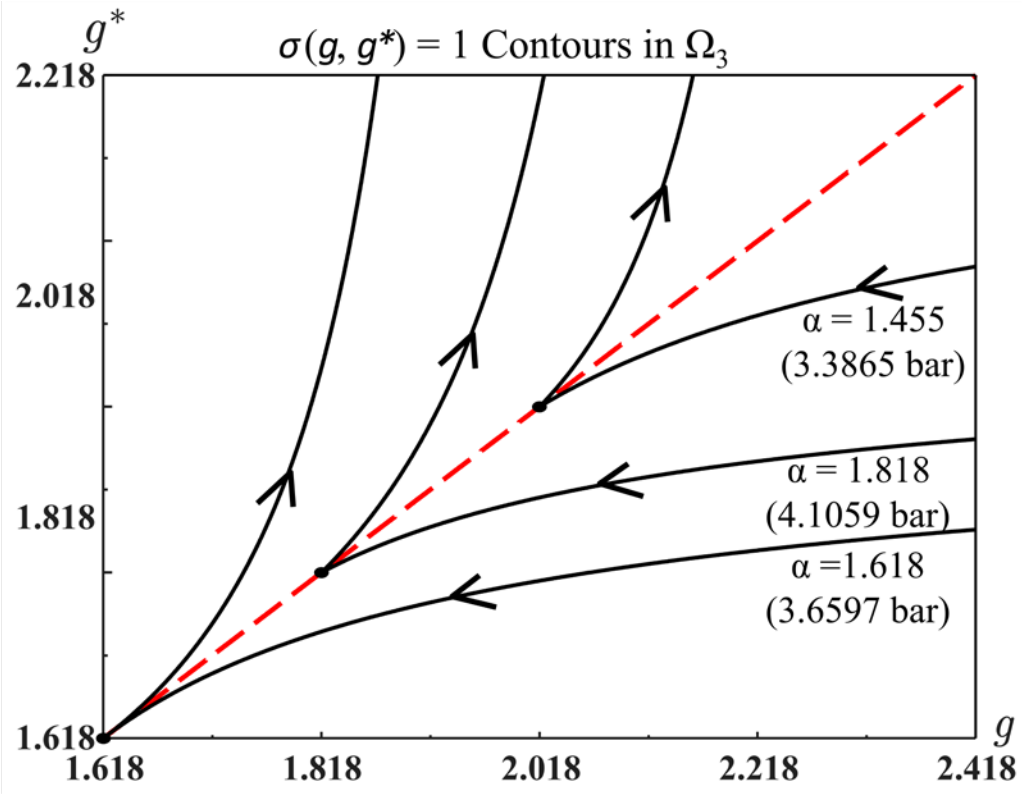

FIG 4. Trajectories at the $\phi$-bridge in $\Omega_3$ depicted from non-overlapping iso-dissipative $\sigma(g, g^*) = 1$ contours. Both the symmetric cusp at the $\phi$-point and the asymmetric cusp ($f < f^*$ for $\alpha < \phi$ and $f > f^*$ for $\alpha > \phi$) away from the $\phi$-point are shown.

Figure 3 shows NEP variations near the lock-out transition and the $\phi$-bridge in regime $\Omega_2$, while Fig. 4 shows trajectories at the $\phi$-bridge (defined as an algebraic singularity of order 2) in regime $\Omega_3$. Using an asymptotic analysis near the singularity based on $g = \Phi(\alpha) + \varepsilon$, $g^* = \Phi^*(\alpha) + \varepsilon^*$, the method of undetermined coefficients, and order-by-order matching in $\varepsilon$, we obtain the following topological cusp consisting of two branch paths at $\phi$-point; in the case of $\sigma(g, g^*) = 1$,

$$\varepsilon^*_{1,2} = \varepsilon \pm \sqrt{\frac{\phi-1}{2}}\varepsilon^2 + \frac{1}{2\phi}\varepsilon^3 + O(\varepsilon^4), \quad (15)$$

with the second derivatives, $d^2\varepsilon_1^*/d\varepsilon^2(0) = -d^2\varepsilon_2^*/d\varepsilon^2(0) = \sqrt{2(\phi - 1)}$, and the same geometrical curvature, $\sqrt{\phi - 1}/4\phi$.

At the $\phi$-bridge ($\epsilon_T \equiv [T - T_c(\alpha)]/T_c(\alpha)$, based on the critical temperature $T_c$ [14,57]), using $\frac{\partial S}{\partial f^{-1}} \propto (f^{-1})^{-2} + C\ \mathrm{sign}(\epsilon_T)(f^{-1})^{-1}$, which is deduced from (13), alongside a relation $f^{-1} \propto (-\ln|\epsilon_T|)^{-2}$, the algebraic cusp in the fluctuation-entropy production space transforms into a *logarithmic divergence*, $\frac{\partial S}{\partial f^{-1}} \frac{\partial f^{-1}}{\partial \ln|\epsilon_T|} \propto -\ln|\epsilon_T| + C\ \mathrm{sign}(\epsilon_T)(-\ln|\epsilon_T|)^{-1}$, in the temperature-specific heat space [58]. The specific heat then takes a simple form: for instance, $a[-\ln|\epsilon_T| + b\ \mathrm{sign}(\epsilon_T)(-\ln|\epsilon_T|)^{-1}] + c$, where $a = c_1/(p + c_2)$, $b = c_3[1 + c_4(p - p_\phi)^2]$, $c = c_5 - p$. Note that the asymmetric fluctuation mode maps onto the correction validated by microgravity orbital datasets [59,60].

In contrast, using $\frac{\partial S}{\partial F} \propto |\ln F^n|$ where $F \equiv 1 + \epsilon\Phi(\alpha)f$, a weaker (integrable) logarithmic singularity of the lock-in ($F \to 0$) in the fluctuation space is heavily amplified by the 3D spatial constraint, $F \propto |\epsilon_T|^{-1}$, into a stronger *power-law divergence* (nonequilibrium first-order transition) for the specific heat, $\frac{\partial S}{\partial F} \frac{\partial F}{\partial \ln|\epsilon_T|} \propto \frac{n\ln(1/|\epsilon_T|)}{|\epsilon_T|}$, which preserves the logarithmic envelope in the numerator as an intrinsic correction-to-scaling term. This envelope provides a theoretical resolution to the long-standing empirical anomalies of exponent-shifting that frequently plague pure power-law fittings.

Our theory yields several definitive predictions amenable to immediate experimental and computational validation. Among them, identifying $p_\phi(3.6597\ \mathrm{bar})$ value and its peak in *two* fluctuations $(f, f^*)$ stands as an immediate priority. Next, given that the critical pressure of 2.2811 bar predicted by the $\phi$-tri-junction theory deviates by only 0.092% from the NIST REFPROP 10 standard (2.2832 bar), high-precision *P-V-T* measurements near the critical point via capacitance diaphragm gauges are required to validate this prediction experimentally. Further, computational or experimental verification of 3-fold and 6-fold correlations is crucial to establishing a causal link between symmetry breaking and superfluidity.

*Contact author: myong@gnu.ac.kr

*Acknowledgments*—The author acknowledges support from the National Research Foundation of Korea (NRF) grant funded by the Ministry of Science and ICT (RS-2024-00397400) and the Korea AeroSpace Administration grant (No. RS-2026-25627065), Republic of Korea.

*Data availability*—No new data were created or analyzed in this study.

*Conflict of interest*—The author has no conflicts to disclose.

*Contact author: myong@gnu.ac.kr

*Contact author: myong@gnu.ac.kr